\documentclass[11pt,letterpaper,oneside]{article}
\usepackage[letterpaper,hmargin=1.06in,top=1.06in,bottom=1.08in,includefoot,footskip=23pt]{geometry}
\usepackage[T1]{fontenc}
\usepackage{lmodern,amsmath,amssymb,amsthm,microtype}
\microtypesetup{protrusion=false}
\ifdefined\pdfglyphtounicode
  \InputIfFileExists{glyphtounicode-cmr.tex}{}{}
\fi

\usepackage[hidelinks]{hyperref}
\usepackage{orcidlink}
\newcommand{\papertitle}{Parity Learning Beyond Constant Passes}
\hypersetup{pdftitle={\papertitle},pdfauthor={Chunran Zhang},
  pdfsubject={Space complexity of learning parity in multiple passes}}
\newcommand{\ceil}[1]{\left\lceil #1\right\rceil}
\newcommand{\floor}[1]{\left\lfloor #1\right\rfloor}
\newcommand{\F}{\mathbb F_2}
\newcommand{\E}{\mathbb E}
\newcommand{\ind}{\mathbf 1}
\newcommand{\Kry}{\mathcal K}
\newcommand{\Obs}{\mathcal O}
\newtheorem{theorem}{Theorem}
\newtheorem{corollary}[theorem]{Corollary}
\newtheorem*{statelemma}{State lemma}
\newtheorem*{intervallemma}{Interval lemma}
\newtheorem*{orbitlemma}{Orbit lemma}
\begin{document}
\begin{center}
{\LARGE\bfseries\mbox{\papertitle}\par}
\vspace{1.2em}
{\large Chunran Zhang\,\orcidlink{0009-0005-8865-2090}\par}
\vspace{.3em}
School of Computing and Artificial Intelligence\\
Southwest Jiaotong University\\
\href{mailto:chronis@my.swjtu.edu.cn}{\texttt{chronis@my.swjtu.edu.cn}}
\end{center}
\begin{abstract}
Let $x,a_1,\ldots,a_m$ be independent uniform vectors in $\F^n$.
How much space is needed to recover $x$ with probability at least
$2/3$ from the pairs $(a_i,a_i\cdot x)$ in $P$ passes in the same order?

For all sufficiently large $n$ and $n+1\le m\le2^{\floor{n/1024}}$,
the answer in the ordered branching program model is
$\Theta(n+n^2/P)$ bits, uniformly in $P\ge1$. With only $n$ pairs
even unlimited space does not suffice. Throughout this range of $m$,
if the product of space and passes is $o(n^2)$, the success probability
is at most $2^{-\Omega(n)}$. This gives a negative answer to a
question of Lyu, Tal, Wu and Yang (FOCS~2023).

For the lower bound we run the passes side by side on each interval.
When a likelihood ratio first exceeds a given bound, we cut the tape
at the ends of the corresponding interval. For a fixed secret and
prescribed boundary states the three pieces can be checked independently.
For the upper bound we keep projections of successive powers of the
matrix of the first $n$ rows. One extra row suffices even when this
matrix is singular.
\end{abstract}
\section{Introduction}

Choose $x,a_1,\ldots,a_m$ independently and uniformly from $\F^n$.
We are given
\[
                 (a_1,a_1\cdot x),\ldots,(a_m,a_m\cdot x).
\]
How much space can we save by reading this list more than once?

In one pass we can store a basis of the equations in $O(n^2)$ bits.
Raz~\cite{raz} showed that any one-pass algorithm using $o(n^2)$ bits
needs exponentially many samples for constant success probability.
For two passes Garg, Raz and Tal~\cite{two} proved a lower bound of
$\Omega(n^{3/2})$ bits for fewer than $2^{c\sqrt n}$ samples,
where $c>0$ is a sufficiently small constant. Lyu, Tal, Wu and
Yang~\cite{constant} proved the quadratic lower bound for every
constant number of passes.

How does the space depend on the number $P$ of passes?
For $2\le P\le 2^n$, Lyu et al.~\cite[Theorem~7]{constant} also gave
a $P$-pass algorithm using $O(n^2/\log P)$ bits and $O(Pn)$ samples.
They ask~\cite[Section~2.5]{constant} whether
$n^{o(1)}$ passes suffice with $n^{2-\Omega(1)}$ bits and
$2^{n^{1-\Omega(1)}}$ samples.

\subsection{Main results}

Each pass reads the same list in order. The final state determines
the guess. Write $S(n,P,m)$ for the least number of bits with which
one can recover $x$ with probability at least $2/3$, when possible.

\begin{theorem}\label{thm:main}
Let $n\ge3$ and $P\ge1$. Success with probability at least $2/3$
is possible if and only if $m\ge n+1$. If $n\ge 2^{16}$ and
$n+1\le m\le 2^{\floor{n/1024}}$, then
\[
                  S(n,P,m)=\Theta\left(n+\frac{n^2}{P}\right),
\]
where the comparison constants are absolute.
\end{theorem}

For example, $\ceil{\sqrt n}$ passes require $\Theta(n^{3/2})$ bits
even if we use all $2^{\floor{n/1024}}$ samples. The first $n+1$
already suffice for the upper bound.

We use ordered branching programs as in~\cite[Definitions~2--4]{constant}. For an integer $S\ge0$, an $S$-bit
program has a fixed initial state and at most $2^S$ states at each step.
On pass $p$ at position $i$ the new state is any function of the old state
and $(a_i,a_i\cdot x)$. The function may depend on $p$ and $i$.
The last state of one pass is the first state of the next.
There is no restriction on the time spent on a transition.
Randomization cannot improve the optimum, since some choice of
the coins gives at least the average success probability.

The next bound on the success probability depends on $P$ and $S$
only through their product.

\begin{theorem}\label{thm:product}
Let $r\ge64$ be an integer, $n\ge1024r$, $P\ge1$ and $m\le 2^r$.
If $PS\le r^2$, an $S$-bit program recovers $x$ with probability
at most $2^{-r}$.
\end{theorem}

\begin{corollary}\label{cor:question}
For any fixed $\delta,\eta>0$, a program using $n^{o(1)}$ passes,
$O(n^{2-\delta})$ bits and $2^{O(n^{1-\eta})}$ samples succeeds
with probability at most $2^{-\floor{n/1024}}$ for all sufficiently
large $n$.
\end{corollary}
\begin{proof}
Take $r=\floor{n/1024}$. Eventually $P\le n^{\delta/2}$, so
$PS=O(n^{2-\delta/2})=o(n^2)$. Since $n^{1-\eta}=o(n)$, we also
have $m\le2^r$ for all sufficiently large $n$.
\end{proof}

This settles the question of Lyu et al.~\cite[Section~2.5]{constant}.

To obtain the lower bound in Theorem~\ref{thm:main} take the same $r$.
There are at most $2^S$ possible guesses. Thus success above $1/2$
requires both $S\ge n$ and $PS>r^2$. Since $n\le2048r$, we get
$Pn+n^2\le(1+2^{22})PS$.

The least number of passes for linear space is $\Theta(n)$
in the stated sample range. With sufficiently many samples one pass
suffices. Keep the labels of the unit vectors as they occur.
The probability of missing any of them is at most $n(1-2^{-n})^m$.

\subsection{Proof overview}

The state at the start of the second pass may depend on every
equation we are about to read. Fixing this state lets us apply a
one-pass bound. But a bound of $2^{-\Omega(n)}$ for each fixed
start may be lost on summing over $2^S$ starts. The transfer lemma
of Garg, Raz and Tal~\cite{two} controls this loss. Successive
applications in~\cite{constant} give a space lower bound of
$n^{2-o(1)}$ for $o(\log\log n)$ passes.

For one pass, Raz~\cite{many} and Garg, Raz and Tal~\cite{extractor}
bound the probability of reaching a \emph{fixed} significant vertex
in a truncated computation by $2^{-\Omega(n^2)}$ for parity.
We can sum such a bound over $2^{O(PS)}$ choices when $PS$ is a
small enough multiple of $n^2$. We must still account for the more
frequent events discarded along the way.

Replace the labels by independent fair bits to obtain a reference
tape. For fixed $x$ compare the probability of reaching a state
on the correctly labelled tape with that on the reference tape.
When the ratio is too large, discard the paths to this state in
the numerator alone.

Fix the states entering an interval on the first $p$ passes.
Run these passes side by side. Each row contributes just one
likelihood factor, however many times we read it.

Why check every interval? Suppose the first deletion occurs
at position $b$ on pass $p$ for the interval $[a,b]$.
We have read the part before $a$ and the interval itself $p$ times,
and the part after $b$ only $p-1$ times. For each piece scanned at
least once, every nonempty proper prefix was checked on its last scan.
We need prefixes starting at $a$ or $b+1$ as well as at $1$.

Fix the boundary states. On the reference tape the probability
of seeing them is a product of three probabilities, one for each
piece. These products sum to one. If the three ratios have small
fourth moments, the probability of a first deletion with these states
is at most $2^{-\Omega(r)}$ times this product. Otherwise the
product itself is $2^{-\Omega(r^2)}$ and we can afford to sum
over the $2^{O(PS)}$ choices of states. Section~\ref{sec:lower} gives the details.

Liu, Nguyen and Yang~\cite[Section~1.2 of the full version]{linear}
observed that Wiedemann's algorithm~\cite{wiedemann} gives $O(n)$
space in $O(n)$ passes. We use Coppersmith's block method~\cite{block}
to obtain the intermediate bounds.

Let $A$ be the matrix of the first $n$ rows. One pass multiplies
a block of $k$ vectors by $A$. We use $d$ successive powers of $A$
to write a candidate solution and the same powers to check it.
The resulting square matrix has $d^2$ blocks of size $k\times k$.
Since block $(i,j)$ depends only on $i+j$, it suffices to keep
$2d-1$ blocks. For $kd=\Theta(n)$ these take $O(nk)$ bits.
Taking $d$ of order $P$ saves a factor of $P$ until $k$ is constant.

Since $A$ may be singular, we keep one extra equation.
In Section~\ref{sec:upper} we count pairs of secrets with the same
labels and show that any fixed rule for choosing a solution
recovers $x$ with probability at least $3/4$.

\section{The lower bound}\label{sec:lower}

Fix a program as in Theorem~\ref{thm:product}. Put
\[
                R=2^r,\qquad H=R^{16},\qquad K=H^5=R^{80}.
\]
Thus $2^n\ge R^{1024}$. On the reference tape, with law $Q$, all
pairs $(a,b)$ are independent and uniform in $\F^n\times\F$.
For $w\in\F^n$ let $P_w$ be the law of the tape given $x=w$.
The density of one sample under $P_w$ relative to $Q$ is
\[
                    D_w(a,b)=1+(-1)^{b+a\cdot w}.
\]
Under either law all passes read the same tape.
Write $\E_w$ for the uniform average over $w$.

\subsection{The moment bound}

Consider a one-pass program of arbitrary width with a fixed start.
Write $Z_i$ for its state after $i$ samples
and $q_i(z)=Q(Z_i=z)$. On arrival at $z$ put
\[
 L_i(z,w)=
 \frac{P_w(Z_i=z,\ \text{no deletion before time }i)}{q_i(z)}.
\]
Set the ratio to zero when the denominator vanishes. Initially $L_0=1$ at the starting
state. Delete the mass for $w$ at $z$ if $L_i(z,w)>K$, leaving
\[
                   B_i(z,w)=L_i(z,w)\ind_{\{L_i(z,w)\le K\}}.
\]
We keep every path in $q_i$. Thus, writing $Y$ for the next pair,
for $q_{i+1}(z')>0$ we have
\begin{equation}\label{eq:update}
 L_{i+1}(z',w)=
 \E_Q\big[B_i(Z_i,w)D_w(Y)\mid Z_{i+1}=z'\big].
\end{equation}
Indeed, each $(z,y)$ leading to $z'$ contributes
$q_i(z)Q(Y=y)$ to the denominator and this quantity times
$B_i(z,w)D_w(y)$ to the numerator. In particular $0\le L_i\le2K$
even before deletion.

Why take a fourth moment? The three pieces of the tape contribute
one ratio each. For the middle piece we also bound the indicator
of a deletion by the ratio divided by $K$. Thus the middle ratio
occurs twice.

\begin{statelemma}
For any $i\le R$ and state $z$,
\[
         \E_w L_i(z,w)^4\ge H^4
         \quad\Longrightarrow\quad
         q_i(z)\le 2(2/H)^r.
\]
\end{statelemma}
\begin{proof}
Fix $i,z$ and write $L(w)=L_i(z,w)$. Take $f=L^3$.
Averaging $f$ against the likelihood ratio gives $\E_w L^3$ at
the start and $\E_w L^4$ at $z$. By the arithmetic--geometric mean inequality,
$4HL^3\le H^4+3L^4$. Since $\E_w L^4\ge H^4\ge H$, we get
$H\E_w L^3\le \E_w L^4$ and
\[
                    \frac{1+\E_w L^3}{1+\E_w L^4}\le\frac2H.
\]

To raise this saving to the $r$th power, put
\[
           M_j=\E_Q\left[\big(1+\E_w f(w)L_j(Z_j,w)\big)^r\right].
\]
The contribution of $z$ to $M_i$ gives
$q_i(z)(1+\E_w L^4)^r\le M_i$. Since $M_0=(1+\E_w L^3)^r$,
it suffices to prove $M_i\le2M_0$.

By~\eqref{eq:update} and convexity, $M_{j+1}$ is at most
\[
           \E_Q\left[\big(1+\E_w f(w)B_j(Z_j,w)D_w(Y)\big)^r\right].
\]
Fix $u$ with $q_j(u)>0$. Given $Z_j=u$ under $Q$, the next pair
$Y=(a,b)$ is uniform. Put $g(w)=f(w)B_j(u,w)$, $X=\E_w g(w)$ and
$\Delta=\E_w g(w)(D_w(Y)-1)$. Then $|\Delta|\le X$ and
\[
        \E_Y\Delta=0,\qquad
        \E_Y\Delta^2=2^{-n}\E_w g(w)^2\le 2^{-n}(2K)^8.
\]
Indeed, the cross term for $w,w'$ has sign $(-1)^{a\cdot(w+w')}$,
which averages to zero unless $w=w'$.

For $|t|\le1$ the binomial expansion gives
$(1+t)^r\le1+rt+2^rt^2$. Take $t=\Delta/(1+X)$.
The linear term disappears on averaging, so
\[
 \E_Y[(1+X+\Delta)^r]\le
 \left(1+\frac{2^r(2K)^8}{2^n}\right)(1+X)^r
 \le (1+R^{-2})(1+X)^r,
\]
where we used $2K\le R^{81}$ and $2^n\ge R^{1024}$.
Since $B_j\le L_j$, averaging over $u$ gives
$M_{j+1}\le(1+R^{-2})M_j$. Now $i\le R$ and
$(1+R^{-2})^i\le\sum_{\ell\ge0}R^{-\ell}\le2$.
\end{proof}

\subsection{The first deletion}

Fix an interval $I$ and the states entering it on the first $p$
passes. Run the $p$ scans of $I$ in parallel, giving the same pair
to every coordinate. This is a one-pass program from the tuple
of entrances to the tuple of exits. For prescribed exits write
$q_I$ for their reference probability and $L_I(w)$ for the ratio on
arrival. An empty interval leaves the state unchanged. For zero
passes there is only one state. In either case the actual exit has
$q_I=L_I(w)=1$.

After position $b$ on pass $p$, check each $I=[a,b]$ with
$1\le a\le b$. Use the actual states just before $a$ and just
after $b$ on the first $p$ passes as entrances and exits.
The check is bad if $L_I(x)>K$. Deletions occur only in the
auxiliary scans and leave the original computation unchanged.

Let $E_{p,a,b}$ be the event that this check is bad and no check
at an earlier step was bad. Several checks at the same step may
qualify.

\begin{intervallemma}
For each $p,a,b$,
\[
          \Pr(E_{p,a,b})\le
          \frac{H^4}{K}+2^{3PS}(2K)^3\,2(2/H)^r.
\]
\end{intervallemma}
\begin{proof}
Cut the tape just before $a$ and just after $b$. Write $A,B,C$ for
the three pieces, in order. Stop just after $B$ on pass $p$.
For $p=2$ we have read $ABCAB$. In general we have read
$(ABC)^{p-1}AB$.

In pass $j$ let $u_j,v_j,z_j$ be the states at the start, after
$A$ and after $B$, respectively. Fix
\[
                 \tau=(u_j,v_j,z_j)_{1\le j\le p},
\]
with $u_1$ the initial state. Each of the following requirements
can be checked on just one piece. Its line gives the entrances
and exits defining $q_I,L_I$ for that piece.
\[
\begin{array}{ccl}
 A & u_j\longmapsto v_j     & (1\le j\le p),\\
 B & v_j\longmapsto z_j     & (1\le j\le p),\\
 C & z_j\longmapsto u_{j+1} & (1\le j<p).
\end{array}
\]
For example, in $ABCAB$ the only requirement on $C$ is to take
$z_1$ to $u_2$. The three lines hold if and only if the computation
has precisely these states. To see this, start at $u_1$ and follow
the maps in order. Since the requirements concern disjoint parts
of the tape,
\begin{equation}\label{eq:partition}
              Q(\tau)=q_Aq_Bq_C,\qquad \sum_\tau Q(\tau)=1.
\end{equation}

Consider a nonempty proper prefix of one of the three pieces,
ending at position $i$. For $A$ we checked
$[1,i]$ on pass $p$, and for $B$ we checked $[a,i]$ on pass $p$.
In both cases $i<b$. For $C$, if $p>1$, we checked $[b+1,i]$ on
pass $p-1$, even though $i>b$. When $p=1$ no check is needed
for $C$. Each check starts with the entrances in its line above.
Shortening the scan to a prefix leaves~\eqref{eq:update} unchanged
up to that point. Thus the check uses exactly the ratio for deciding
deletion there. Empty prefixes have ratio one. On $E_{p,a,b}$ all
three scans reach their ends without an earlier deletion.

For fixed $w,\tau$, require on each piece $I$ its line in the
display and no deletion on any proper prefix of $I$. This event
depends only on the samples in $I$ and has probability $q_I L_I(w)$
under $P_w$. Thus the three probabilities multiply. We may drop
all remaining requirements except $L_B(w)>K$. Averaging over $w$
gives
\begin{equation}\label{eq:pieces}
 \Pr(E_{p,a,b},\tau)
 \le Q(\tau)\E_w\big[L_A(w)L_B(w)L_C(w)\ind_{\{L_B(w)>K\}}\big].
\end{equation}
Here we dropped the earlier checks straddling a cut. Independence
holds for the three tests with prescribed boundary states. We never
condition on the observed states.

If all three fourth moments are at most $H^4$, then
\[
 L_A L_B L_C\ind_{\{L_B>K\}}\le\frac{L_A L_B^2 L_C}{K}
       \le\frac{L_A^4+2L_B^4+L_C^4}{4K}.
\]
The average in~\eqref{eq:pieces} is at most $H^4/K$. Summing over
these $\tau$ still gives at most $H^4/K$ by~\eqref{eq:partition}.

Otherwise the state lemma gives $q_I\le2(2/H)^r$ on at least one
piece, so the same holds for $Q(\tau)$. Each $L_I$ is at most $2K$.
There are at most $2^{3pS}\le2^{3PS}$ choices of $\tau$.
\end{proof}

\newpage
\subsection{The success probability}

We now finish the proof of Theorem~\ref{thm:product}.
Suppose $P\le R$. The first term in the interval lemma is $R^{-16}$.
Since $PS\le r^2$, $2K\le R^{81}$ and $H/2\ge R^{15}$,
the second is at most
\[
                    R^{3r} R^{243} R^{1-15r}\le R^{-16}.
\]
There are at most $Pm^2\le R^3$ checks. Summing over all possible first
bad checks bounds the probability of any bad check by $2R^{-13}$.

For a nonempty tape take $B$ to be the whole tape and $p=P$.
Each $\tau$ gives a single guess $w$. To succeed without a bad
check we need $x=w$ and $L_B(w)\le K$. As in~\eqref{eq:pieces}
the contribution is at most $2^{-n}Q(\tau)K$. Summing gives
\[
                   \Pr(\text{success})\le 2R^{-13}+K2^{-n}\le1/R.
\]
For $m=0$ a fixed guess succeeds with probability $2^{-n}$.
Finally, if $P>R$ then $PS\le r^2$ implies $S<r$. There are at most $2^S$
possible guesses, so success is at most $2^{S-n}\le1/R$.
\hfill$\square$

\section{The upper bound}\label{sec:upper}

\subsection{The sample threshold}\label{sec:samples}

We match the space lower bound using just $n+1$ equations.
Even with unlimited space we cannot omit the extra equation.

Indeed, with $n$ equations the probability of full rank is
\[
 \prod_{i=0}^{n-1}(1-2^{i-n})\le
 \prod_{j=1}^3(1-2^{-j})=\frac{21}{64}<\frac13
 \qquad(n\ge3).
\]
The span of $i$ independent rows contains $2^i$ vectors.
For dependent rows, translation by a nonzero kernel vector preserves
all labels and pairs the secrets. At most one secret in each pair
can be guessed correctly. Thus the success probability is at most
$(1+21/64)/2<2/3$. Fewer equations cannot help.

For the converse take $n+e$ equations, where $e\ge1$.
Fix a deterministic rule for guessing the secret. Let $G$ be any
event depending only on the rows such that on $G$ the rule always
returns a solution. Fix rows in $G$. Charge a wrong answer $y$ on
secret $x$ to the unordered pair $\{x,y\}$. Since $x$ and $y$ give the
same labels, the rule also returns $y$ on secret $y$. Thus each
pair is charged at most once.

A random row gives equal labels on two fixed distinct secrets with
probability $1/2$, since it must be orthogonal to their nonzero
difference. Count all pairs with equal labels, whether or not $G$
holds. Averaging over the rows and dividing by $2^n$ gives
\[
     \Pr(\text{wrong answer},G)\le 2^{-n}\binom{2^n}{2}2^{-n-e}<2^{-e-1}.
\]
Storing $n+1$ equations and returning any solution thus gives success
at least $3/4$. For $e=1$ the same count gives success at least $2/3$
as soon as $\Pr(G)\ge11/12$.

\newpage
\subsection{The block algorithm}

Write the equations as
\[
                         Ax=b,\qquad Cx=g,
\]
where $A$ consists of the first $n$ rows and $C$ of the remaining
$e$ rows. We allow $A$ to be singular.

For $1\le k\le n$ let $U$ take the first $k$ coordinates and
$B=U^{\mathsf T}$. For $d\ge1$ put
\[
   \Kry=[B,\ AB,\ldots,A^{d-1}B],\qquad
   \Obs=\begin{bmatrix} U\\ UA\\ \vdots\\ UA^{d-1}\end{bmatrix}.
\]
We use $\Kry$ to write the answer and $\Obs$ to check it.
Suppose $\Kry$ is onto and $\Obs$ is one-to-one. Solve for
$z\in\F^{dk}$ in
\begin{equation}\label{eq:solve}
                    \Obs A\Kry z=\Obs b,\qquad C\Kry z=g.
\end{equation}
There is a solution since we can take $\Kry z=x$. Conversely any
solution satisfies $A\Kry z=b$ by injectivity of $\Obs$. Thus
$\Kry z$ solves all $n+e$ equations. We need not test the two rank
conditions. Fix a rule depending only on~\eqref{eq:solve} to choose a
solution, taking $z=0$ if none exists.

The matrix $\Obs A\Kry$ has $d^2$ blocks, but its $(i,j)$ block is
$UA^{i+j+1}B$ for $0\le i,j<d$. There are only $2d-1$ possible
exponents. Following Coppersmith~\cite{block}, we store the
blocks by exponent. For convenience we keep a table of $2d$ rows.
Row $i$, for $0\le i<2d$, is
\begin{equation}\label{eq:table}
              \big(UA^{i+1}B,\ CA^iB,\ UA^i b,\ g\big).
\end{equation}
The first component gives $\Obs A\Kry$. The first $d$ rows of the
remaining components give $C\Kry$, $\Obs b$ and $g$. We store
neither $\Kry$ nor $\Obs$.

\paragraph{Filling the table.}
Start pass $i+1$ with $V=A^iB$. Each row of $A$ gives one row of
$AV$ by multiplying the incoming row by $V$. In the same way the
remaining $e$ rows give $CV$. On the first pass the labels give
$b,g$. On later passes we also multiply the vector $A^{i-1}b$
from the preceding pass by $A$. Thus we obtain row $i$
of~\eqref{eq:table} and keep $AV,A^i b$ for the next pass.

\paragraph{Reading out the answer.}
Write $z=(z_0,\ldots,z_{d-1})$ in blocks of length $k$.
Reset $V=B$ and $y=0$. For $j=0,\ldots,d-1$ use one pass to replace
\[
                        (V,y)\quad\text{by}\quad(AV,y+Vz_j).
\]
The block $z_j$ is a function of the table. Since transitions are
unrestricted, we can use this function directly without storing $z$.
At the end
$y=\sum_{j<d}A^jBz_j=\Kry z$.

The $3d$ passes use the table, a block and a vector, and buffers
for the new block, the product with $C$, the new vector and $g$.
Together these take
\begin{equation}\label{eq:bits}
               2d(k^2+ek+k+e)+2nk+2n+ek+e
\end{equation}
bits. The layer specifies the pass and position.

\newpage
\paragraph{The two rank conditions.}
We bound the probability that $\Obs$ fails to be one-to-one.
Put $W=\ker U$. Failure of injectivity of $\Obs$ means that for some
nonzero $v$, the vectors $v,Av,\ldots,A^{d-1}v$ all lie in $W$.
We count the possible initial parts of such a sequence.

\begin{orbitlemma}
Let $A$ be a uniform $n\times n$ binary matrix, $W$ a fixed
subspace of codimension $k\ge2$ and $d\ge1$. Then
\[
 \Pr\big(\exists v\ne0:\ v,Av,\ldots,A^{d-1}v\in W\big)
 \le 2^{n-kd}+\frac{1}{2^{k-1}-1}.
\]
\end{orbitlemma}
\begin{proof}
Prescribing the images of $s$ linearly independent vectors costs a
factor $2^{-ns}$ in probability. Indeed, extend them to a basis and
choose the images of the remaining basis vectors freely.

If the $d$ vectors are linearly independent, each of at most $|W|^d$
choices prescribes $d-1$ images. This gives at most
$|W|^d2^{-n(d-1)}=2^{n-kd}$.

Otherwise take the least $s$ with $A^sv$ in the span of its
predecessors. Then $1\le s<d$. There are at most $|W|^s$ choices
for the first $s$ vectors and $2^s$ choices for the next one.
This prescribes $s$ images. Summing gives at most
\[
             \sum_{s=1}^{d-1}|W|^s2^s2^{-ns}
             \le\sum_{s\ge1}2^{-(k-1)s}=\frac1{2^{k-1}-1}.\qedhere
\]
\end{proof}

Apply the lemma also to $A^{\mathsf T}$, since $\Kry^{\mathsf T}$
is $\Obs$ with $A$ replaced by $A^{\mathsf T}$. Take $G$ to be the
event that both rank conditions hold. By the pair count in
Section~\ref{sec:samples} and a union bound, the failure probability
is at most
\begin{equation}\label{eq:failure}
                 2^{-e-1}+2\left(2^{n-kd}+\frac1{2^{k-1}-1}\right).
\end{equation}
This uses no independence between the rank conditions.

\subsection{The space bound}

Take $n\ge16$ and $1\le e\le8$. For $P\ge24$ it remains to choose
$k$ and $d$ so that $kd\ge2n$ and $3d\le P$. Put
\[
                k=8+\floor{12n/P},\qquad d=1+\floor{2n/k}.
\]
Then $8\le k\le n$ and $2n\le kd\le3n$. Since $k\ge12n/P$,
we have $3d\le3+P/2\le P$. The second term in~\eqref{eq:failure}
is at most $2(2^{-n}+1/127)<1/40$. Thus success is at least
$39/40-2^{-e-1}$, which exceeds $2/3$ for $e=1$ and $97/100$
for $e=8$. Using $k^2+8k+k+8\le4k^2$ and $kd\le3n$
in~\eqref{eq:bits} gives $S\le8dk^2+6nk\le30nk$, whence
\[
                    PS\le30n(8P+12n)\le360(Pn+n^2).
\]

For $P<24$ store the first $n+e$ labelled rows in one pass and
return any solution. The error probability is at most $2^{-e-1}$
and $P(n+1)(n+e)\le360(Pn+n^2)$. In both cases leave the state
unchanged on unused rows and passes. Taking $e=1$ completes the proof
of Theorem~\ref{thm:main}.\hfill$\square$

\newpage
\section*{Formal proofs}
Theorems~\ref{thm:main} and~\ref{thm:product} and
Corollary~\ref{cor:question} have been formalized in Lean~4.
The proofs are available as ancillary files and at
\url{https://github.com/crabnon/parity-passes}.
The formal proof gives
\[
  \frac{n+n^2/P}{1+2^{22}}\le S(n,P,m)\le360(n+n^2/P)
\]
for $n\ge2^{16}$, $P\ge1$ and $n+1\le m\le2^{\floor{n/1024}}$.

\end{document}